\documentclass[aps,prx,reprint,longbibliography]{revtex4-2}
\usepackage{amsmath,amssymb,bm,graphicx,booktabs,xcolor}
\newcommand{\lB}{\ell_B}
\newcommand{\anabasisID}{arXiv:YYYY.YYYYY}
\begin{document}

\title{Quantum phase-space lithography}

\author{Wonyong Chung}
\affiliation{Department of Physics, Princeton University, Princeton, New Jersey 08544, USA}

\begin{abstract}
For an electron in a strong perpendicular magnetic field, the guiding-center
coordinates form a canonical pair, $[\hat X,\hat Y]=+i\lB^2$: the drift plane is a
phase space whose both coordinates are laboratory coordinates, and the frozen-index
guiding-center mode has no frequency of its own, so a laboratory-static electrode
pattern is its complete Hamiltonian. We develop this fact into a
quantitative design method, quantum phase-space lithography: a constructive transfer
function mapping gate voltages to projected guiding-center Hamiltonians through the
electrostatic standoff kernel and the Landau form factor. Its inversion,
conditioning limits, and error budget follow in closed form, and a polynomial
dictionary of drawn Hamiltonians is demonstrated in exact dynamics. There is no
rotating frame, no resonant drive, and no rotating-wave approximation anywhere. Jointly
programmed static magnetic and electric field profiles supply input and output on
one exactly solvable theory backbone: closed-form drift transport across field ratios,
index-selective transmission readout, and transport squeezing. The method's first
target is the quantum Hall plateau transition, whose critical theory has stayed
unsettled through thirty-five years. Measured localization-length exponents near
$\nu\approx2.38$ stand against single-particle network values of $2.59$, and no
experiment separates the interactions, disorder correlations, and dephasing,
because every sample is many-electron and no material retunes its own disorder.
Drawn disorder removes all three: a one-electron experiment has no
interactions by construction; a drawn random landscape resamples at a thousand
realizations per chip. The landscape's statistics and size are mask parameters,
making finite-size scaling an experimental method. The second program is a drawn
lattice realizing the Hofstadter problem with flux per cell set by pitch and field,
reaching unity at $203$\,nm and $0.1$\,T and swept continuously, with a field
gradient that
prints the spectrum's flux axis onto a laboratory coordinate and an adiabatic
lattice slide that operates as a single-electron Thouless pump. The same write chain
realizes the hardware-encoded Gottesman--Kitaev--Preskill lattice of that architecture's founding paper's own Landau-level example. The stabilizer algebra is
exact to all orders in Landau-level mixing at the half-flux pitch $\sqrt{\pi}\lB$
($144$\,nm at $0.1$\,T), the wall amplitudes are microvolts, and the passive
protection depth is capped by the projection's validity margin at a real but modest
value. Every opening measurement runs without guiding-center phase coherence, which is the
one number no existing measurement determines. The coherence time at lithographic
standoffs has a calculable Johnson floor, an unmeasured surface channel, and a
self-hosted measurement that is the program's opening experiment.
\end{abstract}

\maketitle

\section{The platform}\label{sec:intro}

In the frozen-index sector of a Landau level, the projected position operators obey
$[\hat X,\hat Y]=+i\lB^2$ with $\lB^2=\hbar/eB$: the guiding-center plane is a phase
space, and both of its canonical coordinates are laboratory coordinates. The
consequence, long stated in the literature~\cite{dunnejackiw1993,gkp2001}, is that a
scalar potential projected onto the level is not half a Hamiltonian riding a kinetic
term, it is the entire generator of the mode's dynamics. Everywhere else in physics
an electrode writes $V(\mathrm{position})$ and leaves the momentum half of the
Hamiltonian to nature. Because the guiding-center mode is also a
zero-frequency mode (the cyclotron frequency belongs to the relative
coordinate, which is projected out), its generator can be laboratory-static. No
rotating frame defines the quadratures, no drive synthesizes the interaction, and no
rotating-wave approximation is ever taken. This paper develops that structural fact
into an engineering method, quantum phase-space lithography, and states the
experimental program it opens: a two-dimensional electron architecture in which
jointly programmed static, inhomogeneous magnetic and electric fields write
Hamiltonians directly onto the guiding-center phase space and transports states across
field ratios on closed-form drift solutions, and reads them out through quantized
transmission.

The elements of the method are established literature. Drawn saddles squeeze
guiding centers, demonstrated with rotating gases at the 7\,dB level in the rotating
frame~\cite{fletcher2021,crepel2023}; static trap voltages squeeze the radial modes
of a trapped electron~\cite{crimin2021}; driven phase-space engineering has an
inverse-design program of its own~\cite{guo2013,guo2024}; quantum Hall electron
optics draws gate-defined paths and junctions in materials. No platform supplies the
combination: a static-electrode write chain with its resolution limits and
error budget, on the same surface as preparation, transport, and readout of
the written mode. Among two-dimensional electron systems no programmable
guiding-center Hamiltonian engineering exists; the rotating-gas realization of the
drawn saddle has neither electrodes, nor transport theory, nor single-electron
input--output; and rotating-frame oscillator platforms (circuits, ions, optics)
synthesize their non-Gaussian operations by drives and
measurements~\cite{eriksson2024,sakaguchi2023,tasca2011}, a different class of
claim.

The program of this method opens on the quantum Hall plateau transition, the
quantum phase transition of two-dimensional electron physics which after thirty-five
years is still without a settled critical theory. The impasse is structural: experiment
and single-particle numerics disagree on the localization-length exponent, and the
suspects for the gap (interactions, disorder correlations, dephasing) cannot be
separated, because every sample is a many-electron sample and no material retunes
its own disorder. Section~\ref{sec:disorder} states the attack. Drawn disorder is
interaction-free by occupancy, resampleable by reprogramming, and scalable by mask;
the transition's three missing controls arrive on one surface. The second program
(Sec.~\ref{sec:crystal}) is the drawn crystal, the Hofstadter problem at flux per
cell dialed continuously at a tenth of a tesla, its parameter axis printed onto the
chip by the field gradient, probed by a single energy-filtered electron, and slid
adiabatically as a single-electron Thouless pump. Both programs open at the
classical tier, and their first measurements require no guiding-center phase
coherence (Table~\ref{tab:glance}).

The platform also inherits a quantum-architecture thrust. At half a flux quantum per cell the drawn lattice is, literally, the
hardware-encoded grid-state Hamiltonian of the founding Gottesman--Kitaev--Preskill
paper's own Landau-level example~\cite{gkp2001}, unrealized on any platform and put
at $\sim\!10^5$\,T in atomic lattice
periods~\cite{rymarz2021}. Section~\ref{sec:grid} brings it to lithographic pitch
and carries the exact stabilizer algebra, the microvolt write
chain, the subsystem protection mechanism, and the validity-margin cap on the
passive protection depth. The architecture is one application of the platform; the
physics program does not depend on it. Section~\ref{sec:orbit} runs the same hardware
across the two-dimensional electron hosts, and Sec.~\ref{sec:limits} states the
resolution limits, the non-Gaussian budget, and the coherence question, whose
deciding measurement (the near-surface noise spectrum at nanometer standoffs,
unmeasured) is the program's opening
experiment. Every two-dimensional charged-particle system has a guiding-center
sector, and in that sector the write chain and its inversion are the general theory
of static control.

\begin{table}[t]
\caption{\label{tab:glance}The platform at a glance: the two-tier feasibility
structure. The lower tier is concrete now (closed forms, exact-dynamics
demonstration, or demonstrated fabrication practice), and none of it requires
guiding-center phase coherence. The upper tier is gated by the one number no
existing measurement determines; its measurement is itself performable with the
platform's own instruments and is the program's opening experiment
(Sec.~\ref{sec:limits}). The tiers fail independently: no single result voids the
platform; one decides how high the quantum tier reaches.}
\begin{ruledtabular}
\begin{tabular}{p{0.37\columnwidth}cp{0.40\columnwidth}}
Capability & $\tau_{\rm coh}$? & Status \\
\hline
Write chain: gate pattern $\to$ projected Hamiltonian (Sec.~\ref{sec:writelaw}) &
no & closed form with inversion, conditioning limits, error budget \\
Polynomial dictionary in real geometry (Sec.~\ref{sec:demo}) & no & executed in
exact dynamics through Maxwell-consistent electrodes \\
Opening measurements: percolation statistics, Weiss oscillations
(Secs.~\ref{sec:disorder},~\ref{sec:crystal}) & no & classical tier against exact
theory; patterned-gate practice exists at these pitches \\
Drawn-crystal gap spectroscopy; lattice written and measured
(Secs.~\ref{sec:crystal},~\ref{sec:grid}) & no & transmission spectroscopy reads
level structure, not guiding-center phase \\
Transport, index readout, transport squeezing (Sec.~\ref{sec:io}) & no &
closed-form exponential profiles~\cite{chung2026control,chung2026squeezing} \\
Localization-length ladder; grid states and logical operations
(Secs.~\ref{sec:disorder},~\ref{sec:grid}) & \textbf{yes} & coherence over device
and storage scales: $\tau_{\rm coh}$ at lithographic standoffs undetermined
(Sec.~\ref{sec:limits}) \\
The deciding measurement & --- & self-hosted: comb linewidth, drawn interferometer,
the cycle run as its own Ramsey \\
\end{tabular}
\end{ruledtabular}
\end{table}

\section{The write chain}\label{sec:writelaw}

\emph{The mode.} For the electron ($q=-e$) in $\mathbf B=+B_0\hat z$, the
guiding-center operators $\hat X=\hat x-\hat\pi_y/eB_0$, $\hat Y=\hat y+\hat\pi_x/eB_0$
commute with the cyclotron (relative) coordinate and obey $[\hat X,\hat Y]=+i\lB^2$.
Within level $n$ the free Hamiltonian is the constant $E_n$; the mode has no frequency
and no kinetic term. A static potential $\varphi(x,y)$ on the plane projects to
\begin{align}
  \hat H_n \;&=\; E_n \;+\; q\!\int\!\frac{d^2k}{(2\pi)^2}\,
  \tilde\varphi(\mathbf k)\,F_n(k)\,e^{i\mathbf k\cdot\hat{\mathbf R}},
  \nonumber\\
  F_n(k)\;&=\;e^{-k^2\lB^2/4}L_n\!\big(k^2\lB^2/2\big),
  \label{eq:projection}
\end{align}
the Weyl quantization of the gyro-averaged potential: the level-$n$ smearing kernel is
the Fock-state Wigner function of the cyclotron mode (a Gaussian of variance
$\lB^2/2$ per axis at $n=0$). Equation~\eqref{eq:projection} is the entire
Hamiltonian of the mode, and the flow it generates is the drift flow,
$\dot Y=+\partial_X\varphi/B_0$, $\dot X=-\partial_Y\varphi/B_0$.

One electron carries two oscillators. The cyclotron mode has a frequency and a
protected quantum number; the guiding-center mode has no frequency and a drawable
Hamiltonian. The frozen-index condition is precisely: hold the first mode's number
while the second is worked.

\emph{The transfer function.} Electrodes live a standoff $h$ from the plane, and
Laplace's equation filters each spatial frequency on the way in; the plane potential
is $K(k)\tilde\varphi_{\rm wall}(k)$ with $K=e^{-kh}$ for a single patterned gate
plane (grounded far boundary; a back gate at distance $d'$ gives
$\sinh(kd')/\sinh(k(h{+}d'))$) and $K=\mathrm{sech}(kh)$ for a symmetric pair carrying
the same pattern. The write path is therefore a linear, diagonal-in-$k$ chain,
\begin{equation}
  \tilde H_n(\mathbf k) \;=\; q\,T_n(k)\,\tilde\varphi_{\rm wall}(\mathbf k),
  \qquad T_n(k)=K(k)\,F_n(k),
  \label{eq:chain}
\end{equation}
and the design rule is its regularized inversion: to realize a target
$h_{\rm target}(X,Y)$, write the mask
$\tilde\varphi_{\rm wall}=\tilde H_{\rm target}/(q\,T_n)$ over the usable band, with a
gain cap $G_n(k)=1/|T_n|\le A_{\max}$ defining the bandwidth
\begin{equation}
  k_{\max}=\frac{2\ln A_{\max}}{\,h+\sqrt{h^2+\lB^2\ln A_{\max}}\,}
  \qquad (n=0,\ \text{single gate}),
  \label{eq:kmax}
\end{equation}
which interpolates between the pixel limit $2\sqrt{\ln A_{\max}}/\lB$ at $h\to0$ and
the standoff limit $\ln A_{\max}/h$ at $\lB\to0$. Regularized variants and voltage
budgets follow standard practice; the demonstration of Sec.~\ref{sec:demo} executed
the finite-electrode instance through real strip geometries. Levels $n\ge1$ carry
exact blind spots: at the zeros of $L_n$ the write vanishes at any voltage
(for $n=1$ at $k\lB=\sqrt2$), and the written sign flips across them. These are
spatial frequencies a chosen level cannot see. The same chain is index-resolved; a
drawing inverted for level $n$ is seen by level $n'$ as the exact Laguerre ratio
$L_{n'}/L_n$ applied mode-by-mode, with leading relative difference
$-(n'-n)k^2\lB^2/2$.

\emph{The error budget.} Landau-level mixing enters at second order with the exact
$n$-independent leading term $-(\lB^2/2\hbar\omega_c)\,|\nabla U|^2$ (the drift-energy
shift $-\tfrac12 m v_d^2$ for a uniform in-plane field), bounded in general by
$\|H^{(2)}_n\|\le\|\mathrm{Var}_n U\|/\hbar\omega_c$; a single written mode of
amplitude $H_k$ carries relative mixing error
$\le(|H_k|/\hbar\omega_c)(F_n^{-2}-1)$, so sharp features saturate the budget first
and the validity margin is a statement about the plane amplitude, not the wall
voltage. Sub-pixel content is smeared exactly by $F_n$,
$0\le 1-F_n\le\min\{2,(2n{+}1)k^2\lB^2/4\}$. Worked instances close on known limits:
the pure cubic drawing $\varphi=c_3x^3$ projects to
$qc_3[\hat X^3+\tfrac32(2n{+}1)\lB^2\hat X]$ exactly (the finite-gyroradius term the
demonstration resolves at its closed-form value), and the pre-compensated mask
$c_3[x^3-\tfrac32(2n{+}1)\lB^2 x]$ writes a pure $\hat X^3$.

\section{Input and output}\label{sec:io}

Transport, preparation, and readout ride one exactly solvable configuration: an
exponential perpendicular-field profile with a matched drive,
$B=B_0e^{-x/\lambda}$, $\varphi=V_0\cos(y/\lambda)e^{-x/\lambda}$, whose balanced
drift is closed-form and whose balance condition quantizes one Landau level per
drive voltage, $eV_0\cos(y_0/\lambda)=(n{+}\tfrac12)\hbar\omega_{c0}$, the
transmission comb~\cite{chung2026control}.

\emph{Index-frozen transport across field
ratios.} The adiabatic invariant pins the index while
$\lB(x)=\ell_{B0}\,e^{x/2\lambda}$ rescales the phase-space cell, so zoom is itself
an operation, moving states between coarse and fine lattice regions.

\emph{Index readout.} The comb is a per-level transmission resonance; it
reads the Landau index and only the index (readout of the guiding-center mode
itself is a separate chain, Sec.~\ref{sec:grid}). 

\emph{Transport squeezing.} Along the balanced
reverse transit the position-quadrature spread contracts relative to the local
vacuum scale as
\begin{equation}
  s_y \;=\; e^{-\Delta x/2\lambda} \;=\; (B_{\rm in}/B_{\rm out})^{1/2},
  \label{eq:slaw}
\end{equation}
the leading-order result of the squeezing analysis of
Ref.~\cite{chung2026squeezing}, which classifies the transit as a number-preserving
converter with no mandated quantum noise in either signal variable.
Equation~\eqref{eq:slaw} holds as stated where the drive profile is locally linear
in $y$: a drawn central channel realizes it exactly, while the vacuum-harmonic
cosine adds a shear set by the drive's $y$-curvature, a realization- and
fringe-dependent term confined to the channel's shoulders by design. Radiation
dressing of transport is negligible at the platform's operating scales.
Spontaneous-emission numbers $\bar N\propto(B_0\lambda)^2$ are $\lesssim10^{-5}$ per
transit at the reference point ($1$\,meV, $0.1$\,T, $1$\,mm)~\cite{chung2026control}.

\section{The polynomial dictionary in a real geometry}\label{sec:demo}

The element set (drawn wells, saddles, junctions, cycles, lattices) amounts to a
guiding-center optics, in a term we adopt here, assembled piecewise across the
literature; the contribution here is its execution through the write chain.
An ensemble of electrons was simulated in exact Lorentz
dynamics through the two-plane realization of the polynomial drawings at
$B_0=0.1$\,T. The drawn cubic produced quadratic shear matching its own projected
Hamilton flow, even in $X$ and index-blind, with the index and the conjugate
coordinate frozen. The drawn quadratic produced linear shear and the drawn linear a
uniform displacement. A null drawing transported nothing since in the frozen-index sector there is no
kinetic backbone. The finite-gyroradius offset resolved at its closed-form value
$A(2n{+}1)\lB^2/2$ and the as-built gate flowed its own
realized drawing.
The
demonstration certifies the premises of the method in real geometries: index and
conjugate-coordinate freezing, area-preserving flow, and the validity margins
($e\varphi\le0.1\,\hbar\omega_c$, features $247\,\lB$ wide). The quantum statement
is then supplied in closed form by Eq.~\eqref{eq:projection}, because an
$H(\hat X)$-only Hamiltonian generates an exact, self-time-ordered phase mask.

The quantum budget of the non-Gaussian element travels with it. Its action is the
phase mask $e^{i\gamma\xi^3}$, and its Wigner negativity and fidelity depend
on input and strength only through $\gamma_{\rm eff}=\gamma\,w_\xi^3$, with $w_\xi$
the input width ratio in the acted-on quadrature. The drawn cubic's dimensionless
strength is $\gamma=\eta\,\omega_c\tau\,(\lB/X_w)^3$ at validity margin $\eta$, and
the demonstration's geometry gives $\gamma=1.7\times10^{-4}$. Negativity is invisible below
$\gamma_{\rm eff}\simeq10^{-2}$ and reaches $4.6\times10^{-3}$ at
$\gamma_{\rm eff}=0.1$ and $0.51$ at $\gamma_{\rm eff}=1$; anti-squeezing the
acted-on quadrature by $+18.4$\,dB reaches $\gamma_{\rm eff}=0.1$ at the
demonstration's geometry, and a micron-scale window at $10^2$-nm standoff reaches
order unity directly. The
realized-profile ripple sets a fabrication tolerance of its own: mask fidelity
$\ge0.99$ requires the drawn profile's fractional derivative ripple
$|r'|_{\max}<0.14/(\gamma R^2 s)$ with $R=X_w/\lB$; at quantum operating points the
write-chain inversion is structural. Cyclic elements carry an additional structural
statement. A closed orbit of a static one-mode flow has unit monodromy trace, so
squeezing per cycle requires the explicit clock that breaks autonomy; in this
architecture that clock is the transit itself, spatial synchronization by static
patterns with pitch matched to the drift, and not a resonant drive.

\section{The interaction-free plateau transition}\label{sec:disorder}

\begin{figure}[t]
  \centering
  \includegraphics[width=\columnwidth]{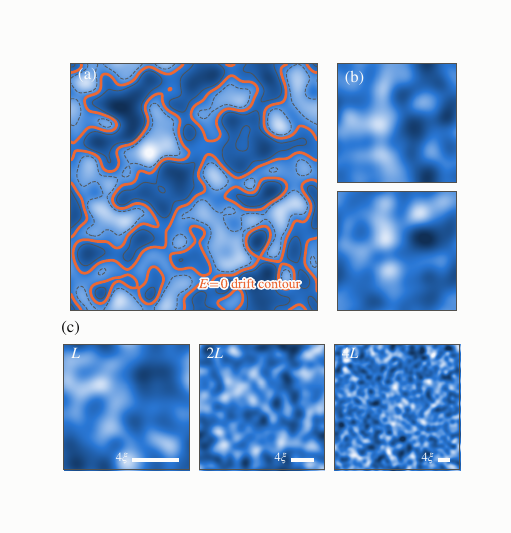}
  \caption{\textbf{Drawn disorder.} (a)~One drawn random landscape (Gaussian
  statistics, chosen correlation length $\xi$, realizable through the write
  chain of Eq.~\eqref{eq:chain}) with drift contours: equipotentials are the
  orbits, and the $E = 0$ contour is the percolation level from which the
  quantum transition grows. (b)~Resampling: a new mask is a new realization of
  the same statistics on the same device. (c)~The same statistics drawn at $L$,
  $2L$, $4L$, the drawn route to finite-size scaling; scale bars mark the fixed
  physical length $8\xi$.}
  \label{fig:disorder}
\end{figure}

The quantum Hall plateau transition is the quantum phase transition of
two-dimensional electron physics, the universal localization--delocalization
transition that every Hall sample crosses between plateaus, and its critical theory
has stayed unsettled through thirty-five years of effort~\cite{huckestein1995}. The
numbers frame the impasse. Measured localization-length exponents sit near
$\nu\approx2.38$, with power-law scaling holding over a decade of
temperature~\cite{li2009}; the single-particle network model gives
$\nu=2.593\,[2.587,2.598]$~\cite{chalker1988,slevin2009}; and the discrepancy's
suspects (electron--electron interactions, disorder correlations, dephasing) cannot
be separated by any existing experiment, because every sample is a many-electron
sample, every material's disorder is frozen at growth, and every measured exponent
therefore arrives convolved with exactly the physics in question. The numerics' own
authors read the disagreement as evidence that noninteracting models cannot explain
the measured transition~\cite{slevin2009}; the statement has never been directly
testable.

Drawn disorder removes the three confounds at once, and each removal is structural
(Fig.~\ref{fig:disorder}). A one-electron experiment has no interactions, by
construction; the pure single-particle universality class is measured for the first
time and held directly against the numerics, with agreement and disagreement
informative in equal measure. A new random landscape is a new mask on the same
device, a thousand disorder realizations per chip where a material experiment has
one, and true ensemble statistics replace the self-averaging assumption. The drawn
landscape's correlation length, strength, and distribution are the write chain's
Fourier content, and the same statistics are drawable at sizes $L$, $2L$, $4L$;
finite-size scaling, the numericists' own method~\cite{slevin2009}, becomes an
experimental one, and the correlated-disorder dependence of the exponent, itself a
named theory debate, becomes a dialed parameter rather than a materials accident.

The opening measurement is classical: percolation of drift contours through drawn
random landscapes, with threshold and contour statistics checked against exact
results, the semiclassical picture from which the quantum transition grows by
tunneling at saddle points~\cite{chalker1988}. The ladder then runs through
localization lengths from transmission of the filtered beam through drawn disorder,
finite-size scaling across drawn sizes, the interaction-free exponent, and the
exponent's dependence on drawn correlations and statistics. The quantum steps engage
single-electron coherence across the drawn sample; the measurement that opens the
program (Sec.~\ref{sec:limits}) sets their reach. The deliverable is decidable: the
ladder ends in a number the field has argued about for a generation.

\section{The drawn crystal}\label{sec:crystal}

\begin{figure}[t]
  \centering
  \includegraphics[width=\columnwidth]{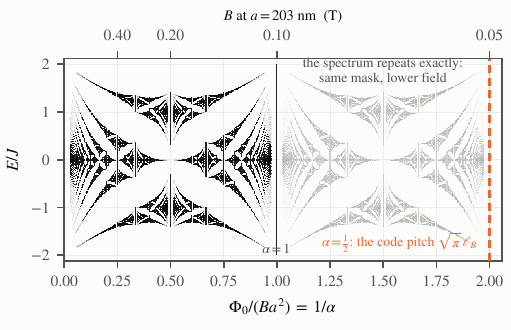}
  \caption{\textbf{The drawn crystal's spectrum on a magnet dial.} Frozen-index
  spectrum of a drawn square two-cosine lattice at pitch $a$ versus
  $\Phi_0/(Ba^2) = 1/\alpha$: the projected lattice carries effective flux
  $1/\alpha$, so the Hofstadter spectrum is traversed in inverse drawn flux,
  exactly periodic in units of the drawn depth $J$. Top axis: the same sweep as
  a field scan at the $a = 203$\,nm mask, two full periods between $0.4$ and
  $0.05$\,T. Integer columns ($\alpha = 1, \tfrac12, \dots$) are the commuting
  points, where the spectrum collapses to the continuous band; the marked
  $\alpha = \tfrac12$ column is the code pitch $\sqrt{\pi}\lB$ of
  Sec.~\ref{sec:grid}; stabilizer commutation and the band collapse are the
  same condition. Along the axis the drawn depth itself carries
  $J \propto e^{-\pi/(2\alpha)}$, equal to $e^{-\pi}$ at the code point.}
  \label{fig:butterfly}
\end{figure}

The periodic pole of the same write chain is the second program. A periodic
Hamiltonian on the noncommutative plane is the Harper--Hofstadter
problem~\cite{hofstadter1976}: phase-space translations are magnetic translations,
bands carry Chern numbers, and the spectrum is organized by the flux per lattice
cell, $\alpha=Ba^2/\Phi_0$. The problem is the founding fractal of two-dimensional
physics, and it has never been measured as what it is. Moir\'e materials reach the
butterfly through ensemble transport in interacting, disordered hosts whose lattice
is fixed per device, with $\alpha\sim1$ demanding tens of tesla through
nanometer-scale cells~\cite{dean2013,hunt2013,ponomarenko2013}; synthetic
realizations in cold atoms and photonic or circuit arrays program the flux but reach
few sites or synthetic dimensions~\cite{aidelsburger2013,miyake2013}. A
continuous-$\alpha$, single-particle, spectrum-resolved Hofstadter measurement does
not exist.

A drawn crystal is that measurement's natural home (Fig.~\ref{fig:butterfly}). The
pitch is a mask parameter and the field is a dial: $\alpha=1$ falls at $a=203$\,nm
and $B_0=0.1$\,T (patterned-gate pitches at a tenth of a tesla), and a fixed-pitch
lattice sweeps a continuous $\alpha$-line as $B_0$ scans. The probe is the
platform's own filtered electron: drawn-crystal gap spectroscopy reads transmission
versus energy and $\alpha$, with gap resolution set by the beam rather than by
temperature~\cite{chung2026control}, against a single-particle baseline that is
closed-form because nothing else lives in the device. The gradient then converts the
parameter axis into a laboratory axis: under the graded backbone a fixed-pitch
lattice carries $\alpha(x)$ sweeping along the chip; the phase diagram prints onto a
coordinate and is read by scanning the injection position. The opening measurement
is classical and calibration-grade: Weiss oscillations of drift transport through a
drawn lattice~\cite{weiss1989}, checked against theory. A drawn lattice also
moves. An adiabatic slide of the pattern is a Thouless pump~\cite{thouless1983}
acting on a single electron: quantized guiding-center displacement per cycle reads
the Hofstadter gaps' Chern numbers as geometry. Pumping has been demonstrated with
atomic gases in band-filling settings~\cite{nakajima2016,lohse2016}, but never with one
particle. Square, rectangular, hexagonal, and quasiperiodic drawn lattices, with
deliberate defects and drawn edges, are mask variants of the same chain; the
Hofstadter-meets-quasicrystal corner is nearly untouched. The correlated frontier is
a prospect. Which lattice geometries and band structures host fractional Chern
insulators is the open question driving the zero-field fractional
discoveries~\cite{cai2023,park2023,lu2024}, studied today in moir\'e hosts where
the lattice is fixed at fabrication; a drawn lattice with counted filling makes the
lattice itself the experimental knob, one added electron at a time toward
degeneracy. The two programs share every piece of hardware, and they compose accordingly: drawn
order and drawn disorder in one landscape (a lattice with chosen vacancy statistics,
a random potential hiding a buried period) is one further mask rather than a new
device.

\section{Hosts and carriers}\label{sec:orbit}

\begingroup
\squeezetable
\begin{table*}[t]
\caption{\label{tab:hosts}The physics arm by host. The guiding-center regime is a
parameter corner of every two-dimensional charged-particle system; each host trades
validity margin, operating temperature, and fabrication maturity differently.
$\Delta$ is the frozen-index margin, the energy scale against which drawn amplitudes
are budgeted (the cyclotron gap; the Dirac gap $E_1$ for monolayer graphene).
``Runs now'' lists experiments available with demonstrated practice at uniform
strong field; the last column lists what the gradient backbone adds and the named
open items.}
\begin{ruledtabular}
\begin{tabular}{lllp{0.215\textwidth}p{0.225\textwidth}}
Host & $\Delta$ (1\,T) & Quantum tier & Runs now (uniform $B$) & The gradient adds / open items \\
\hline
free electrons, vacuum gap & $0.12$\,meV & $\lesssim1$\,K & the dictionary executed
in exact dynamics (Sec.~\ref{sec:demo}); single-electron craft adjacent in the trap
lineage & the full backbone is the program: comb, zoom, drains, transport squeezing \\
electrons on helium / neon & $0.12$\,meV & $\lesssim1$\,K & electron shuttling and
single-shot charge sensing demonstrated; no strong-$B$ guiding-center program yet &
the most accessible full-platform test: add the field profile to existing devices \\
GaAs/AlGaAs 2DEG & $1.7$\,meV & $\sim4$\,K & the patterned-gate canon at exactly
these pitches~\cite{weiss1989}; dot/pump craft adjacent for the dilute limb & the
programmable unit cell replaces refabrication; the comb as a baselined host
spectrometer \\
bilayer graphene & $3.5$\,meV ($m^*{=}0.033\,m_e$) & $\sim10$\,K & mature
gate-defined single-electron dots; hBN stacks at $10$--$30$\,nm standoff & the
$\delta_{01}$-isolated orbital doublet (Sec.~\ref{sec:graphene}); near-uniform
comb; low-$B$ warping bounds \\
monolayer graphene & $E_1=36$\,meV & LN$_2$-class (lowest levels) & same hBN
foundry; the hot-electron optics line & the Dirac comb reads $v_F$ directly;
confinement against Klein tunneling and the spin$\times$valley fourfold are the
named homework \\
moir\'e superlattices & flat-band, tunable & varies & native superlattice periods;
electrically balanced flat bands~\cite{huang2026} & drawn-vs-native period interplay
(prospect) \\
ions over planar electrodes & (classical tier) & --- & trap-standard fabrication;
internal states and optical readout & classical drift logistics with
literally identical equations; the frozen-index quantum tier stays electron-native
($m_e/m$) \\
\end{tabular}
\end{ruledtabular}
\end{table*}
\endgroup

The same hardware runs across hosts, and Table~\ref{tab:hosts} structures the requirements.
Throughout, ``frozen index'' is a statement about one electron's Landau level; it is
independent of the many-electron filling factor $\nu$, and the single-particle
results here are the $\nu\to0$ limit of each host. The comb is an exactly baselined
spectrometer of the host: spacing measures the effective mass, step sharpness the
quantum lifetime, shifts the interaction corrections; because the single-particle
baseline is closed-form, every deviation is interpretable, and the residual is the
physics. Drawn superlattices put a programmable unit cell on quantum Hall physics at
exactly the pitches of the classic patterned-gate experiments~\cite{weiss1989}, with
the cell now written through Eq.~\eqref{eq:chain} rather than fixed in fabrication;
drawn periods against native moir\'e periods extend the arm to moir\'e hosts. The platform's physics deliverable is
the exact baseline plus the write chain, which together convert guiding-center
spectroscopy into a design activity.

The drift-plane theory is mass-free: the drift velocity $E\times B/B^2$, the
magnetic length, the commutator, the transfer function, and the noise-response
kernels contain no mass; mass enters only through $\omega_c=qB/m$, the quantum
energy scale and the validity ceiling. Carriers therefore rank by $\hbar\omega_c$.
Electrons are the native quantum carrier; holes run the identical platform with
signs reversed; ions extend the classical drift tier with literally identical
equations and bring internal states and optical readout (the input--output
element electrons lack), while the frozen-index quantum tier remains
electron-native by the $\omega_c$ hierarchy. These extensions are prospects. The
same surface serves three corners: programmable electron hydraulics in the hot,
weak-field hydrodynamic window; the quantum tier at cold and strong field; and,
between them, drawn-confinement logistics, counted electron droplets steered,
reshaped, and parked as Wigner crystals at low filling, serving as the platform's
counted-electron reservoir. With respect to the quantum-geometry program, under the
dictionary $\Omega\leftrightarrow\lB^2$,
$\varepsilon(\mathbf k)\leftrightarrow U(\hat{\mathbf R})$,
$\mathbf k\leftrightarrow-\hat z\times\hat{\mathbf R}/\lB^2$, the drawn landscape's
exact second-order drift reproduces the nonlinear-Drude and Berry-curvature-dipole
semiclassics~\cite{sodemannfu2015} term by term, including the clean-limit null of
the rectified Hall current (a dissipative effect), and continues them
in closed form into the nonperturbative sweep regime where the expansion fails. The
magnetic axis also admits a materials-native realization: a curved or corrugated
two-dimensional layer in a uniform external field experiences a geometry-programmed
perpendicular-field profile, with shape lithography standing in for magnet shaping, and
imports this drift theory into the curved-nanostructure toolbox.

\subsection{The graphene program}\label{sec:graphene}

Bilayer graphene anchors the near-term in-material arm: the displacement
field that opens its gap already powers mature gate-defined single-electron dots,
the low-energy bands are near-parabolic, so the write chain applies verbatim with
$m^{*}\approx0.03$--$0.04\,m_e$ ($\sim2\times$ the GaAs margin), and hBN gate stacks
put $10$--$30$\,nm standoffs, the fabrication the lattice pitch requires, on the
shelf. The two-band zero-energy manifold is orbitally
two-fold, and a drawn potential couples the orbital pair at first order (at
the lattice pitch, at $2.5\times$ the diagonal write amplitude), so the
single-orbital write is conditional on the same displacement field's orbital
splitting, $\delta_{01}\simeq U\hbar\omega^{*}/\gamma_1$, about a quarter of
$\hbar\omega^{*}$ at $U=100$\,meV. That splitting becomes the host's margin scale,
i.e. an engineering parameter rather than a hard wall. 

Monolayer graphene is the
margin jackpot, which we classify as a design study rather than a near-term host. The Dirac ladder's
first gap is $E_1=36.3\,\mathrm{meV}\times\sqrt{B_0/\mathrm{T}}$, which is $421$\,K
at $1$\,T. At that field $21\times$ GaAs and $313\times$ the free electron with the
ratios growing as $B_0^{-1/2}$, the lowest Landau levels acquire a
liquid-nitrogen-class quantum tier, and the drawn stiffness multiplies by the same
ratio. The standoff--coherence tension of Sec.~\ref{sec:limits} then softens
directly. The projection theory transfers whole, as the $n=0$ write chain is
form-factor-identical to the nonrelativistic one ($F_0=e^{-k^2\lB^2/4}$.
Levels $|n|\ge1$ carry the half-sum $\tfrac12[F_{|n|-1}+F_{|n|}]$ with shifted blind
spots), the lattice pitch $\sqrt{\pi}\lB$ is charge-only, and the drawn $n=0$
Hamiltonian is cleaner than its nonrelativistic counterpart. Aublattice
particle--hole symmetry cancels the second-order Landau-mixing correction exactly
(every even order vanishes), leaving a third-order amplitude renormalization of
$-0.35\%$ at the validity margin. The protection layer of Sec.~\ref{sec:grid}
compounds the margin: converted into the Dirac energy scale, the margin-legal drawn
envelope that yields a $\sim$47\,mK protection gap in GaAs yields $0.3$--$1.0$\,K in
monolayer graphene at $0.1$--$1$\,T (bilayer is capped by $\delta_{01}$). The open question is single-electron confinement against
Klein tunneling (magnetic confinement at operating fields), and the
spin$\times$valley fourfold degeneracy, which is a complication and a candidate resource. The transmission
comb's balance sequence becomes the Dirac sequence, with spacing
$\propto\sqrt{n+1}-\sqrt{n}$, a step at the Dirac point, and uniformity when
replotted in $V^2$. The comb becomes a direct $v_F$ meter, with the absolute
calibration carrying the drive-to-field profile-length ratio of the realized
backbone (a declared design choice; the parabolic comb is blind to it), and the
bilayer's near-parabolic ladder recovers the uniform comb.

\subsection{Lithographed anyonics}

The write chain extends beyond single-particle control into a role the
topological-computing program has long been missing: the control layer. In a
fractional quantum Hall substrate the correlated ground state supplies anyons, which can be described as nature's solution to the drawn-plus-interacting Hamiltonian, and the demonstrated
record of their statistics comes from fixed, fabricated gate
geometries~\cite{nakamura2020,bartolomei2020}. Braiding by moving quasiparticles
remains the acknowledged bottleneck. On this platform the missing pieces are drawn:
a drawn well is a movable quasiparticle trap, governed by the same transfer-function
chain with the coupling set by the fractional charge ($q\to e^{*}$). Transport lanes
are conveyors: reprogramming schedules a braid, and drawn interferometers read fusion
outcomes, with the loop area a programmed number. We refer to this prospect of the program as
\emph{lithographed anyonics}. The platform does not create
the anyons (the substrate's correlated state does), and the governing validity
margin tightens from the cyclotron gap to the many-body gap, kelvin-scale at
$\nu=1/3$ and below that at $5/2$, with the many-body dressing of the write chain
an open question. Further treatment of this prospect is the subject of a future work.

\section{Hardware-encoded grid states}\label{sec:grid}

At half a flux quantum per cell the drawn lattice acquires a second reading. The
midplane pattern $\varphi=-V_{\rm mid}[\cos(k_Lx)+\cos(k_Ly)]$ at
$k_L=2\sqrt{\pi}/\lB$ (pitch $a=\sqrt{\pi}\lB$, half a flux quantum per cell)
projects on the lowest level to
\begin{equation}
  \hat H_L \;=\; J\big[\cos(k_L\hat X)+\cos(k_L\hat Y)\big],
  \qquad J = eV_{\rm mid}\,e^{-\pi},
  \label{eq:gkpham}
\end{equation}
and $e^{ik_L\hat X}$, $e^{ik_L\hat Y}$ are magnetic translations by $2\sqrt{\pi}\lB$,
the stabilizers of the Gottesman--Kitaev--Preskill code, commuting exactly because a
stabilizer loop encloses two flux quanta. The construction is the founding paper's
own Landau-level example: Ref.~\cite{gkp2001} posed a charged particle in a magnetic
field subject to a tunable periodic potential matched to the code cell, wrote this
Hamiltonian down, and noted its nonnormalizable ground manifold. The stabilizer
Hamiltonian was later made explicit in a superconducting-circuit setting, where the
literal electron lattice was put at $\sim\!10^5$\,T for atomic lattice periods and
set aside~\cite{rymarz2021}. Coding theory on the spherical Landau level
followed~\cite{fan2023}. The write chain brings the construction to lithography. The
form-factor cost at this pitch is exactly $e^{-\pi}=1/23.1$. Table~\ref{tab:gkp}
carries the chain across hosts, and at $0.1$\,T and $20$--$30$\,nm standoff the
required wall amplitudes are microvolts, at the $144$\,nm pitch of the
classic patterned-gate experiments~\cite{weiss1989}. The stabilizer algebra survives
Landau-level mixing to all orders: every harmonic the mixing generates lies on the
same reciprocal lattice and commutes with both stabilizers (the second-order
dressing is closed-form, distorting the lattice shape by $3.2\%$ of $J$ at the
validity margin). The code is also channel-matched. A guiding center suffers no loss
(nothing annihilates its position quantum), so its native error is displacement, which is precisely the
error class the code corrects.

\begingroup
\squeezetable
\begin{table}[b]
\caption{\label{tab:gkp}The drawn-lattice write chain across hosts (single top gate;
symmetric-pair values differ by the kernel ratio). $V_{\rm wall}^{*}$ is the wall
amplitude at the validity-limited projected amplitude $J^{*}=\eta e^{-\pi}\Delta$ at
$\eta=0.1$, quoted at standoff $h=20$\,nm; $h_{\max}$ is the largest standoff
reaching $J^{*}$ within a 1\,mV wall amplitude. The margin is accounted per written
mode: $\eta$ caps each cosine's plane amplitude, consistent with the per-mode mixing
bound of Sec.~\ref{sec:writelaw}, so the summed two-cosine drawing reaches
$2\eta\Delta$ at cell extrema. Margin scale: $\Delta=\hbar\omega_c$ for the free
electron, $\Delta=\hbar\omega^{*}$ for bilayer graphene ($m^{*}=0.033\,m_e$;
additionally capped by the orbital splitting $\delta_{01}$,
Sec.~\ref{sec:graphene}), and the Dirac gap $\Delta=E_1$ for monolayer $n=0$. The
pitch is charge-only, identical in every host at fixed $B_0$. Graphene rows follow
from the spinor form factors (Sec.~\ref{sec:graphene}); the monolayer plane
amplitude itself exceeds a 1\,mV cap (the validity margin is the bound, not the
voltage).}
\begin{ruledtabular}
\begin{tabular}{llcccc}
Host & $B_0$ & $a=\sqrt{\pi}\lB$ & $J^{*}/k_B$ & $V^{*}_{\rm wall}$ & $h_{\max}$ \\
\hline
free $e^-$        & 0.1\,T & 144\,nm & 0.58\,mK & 2.8\,$\mu$V & 155\,nm \\
                  & 0.3\,T & 83\,nm  & 1.7\,mK  & 16\,$\mu$V  & 75\,nm  \\
                  & 1.0\,T & 45\,nm  & 5.8\,mK  & 0.18\,mV    & 32\,nm  \\
\hline
bilayer graphene  & 0.1\,T & 144\,nm & 18\,mK   & 84\,$\mu$V  & 77\,nm  \\
                  & 0.3\,T & 83\,nm  & 53\,mK   & 0.48\,mV    & 30\,nm  \\
                  & 1.0\,T & 45\,nm  & 0.18\,K  & 5.6\,mV     & 7.6\,nm \\
\hline
monolayer, $n=0$  & 0.1\,T & 144\,nm & 0.58\,K  & 2.7\,mV     & ---     \\
                  & 0.3\,T & 83\,nm  & 1.0\,K   & 9.0\,mV     & ---     \\
                  & 1.0\,T & 45\,nm  & 1.8\,K   & 58\,mV      & ---     \\
\end{tabular}
\end{ruledtabular}
\end{table}
\endgroup

The drawing supplies no protective gap, a property of the idealized limit on every
platform: the commuting, kinetic-free stabilizer sum has a continuous spectrum (which the
original authors note in a parenthesis; the structureless $\alpha=\tfrac12$ column of
Fig.~\ref{fig:butterfly}), which is the same structural fact that makes the
Hamiltonian drawable complete. The modern theory states precisely what protection then
means. In the modular decomposition the mode factorizes into a logical qubit and a
gauge register (cell parity and intracell position~\cite{pantaleoni2023}), and the
ideal stabilizer Hamiltonian acts on the gauge register alone: it cannot
energetically distinguish logical states, and logical transitions live only on cell
boundaries. Coupled to any detailed-balanced, phase-space-local bath, boundary
weight is exponentially suppressed and the memory self-corrects with lifetime
$\tau\propto e^{2\beta J}$~\cite{cheung2026}; a driven-dissipative circuit
realization of the mechanism now exists~\cite{nathan2025}, and the demonstrated
grid-state record spans post-selected encoding~\cite{fluhmann2019},
measurement-based correction~\cite{campagneibarcq2020,sivak2023}, and dissipative
pumping~\cite{deneeve2022,lachancequirion2024}. On this platform the gauge register
is laboratory geometry, where the electron sits inside the drawn cell, and the bath
census is concrete: in-material hosts carry a detailed-balanced, position-coupled
bath for free (the phonons), leaving the non-equilibrium $1/f$ residue as the
remaining enemy, while vacuum hosts trade that bath away for isolation and
re-introduce it by design at the entry.

The protection depth follows from the margin calculations. Protection lives in the
exponent $2\beta J$, and the validity margin caps $J$ (Sec.~\ref{sec:writelaw}). At
the GaAs design point, a $47$\,mK discretization gap held at $15$--$20$\,mK electron
temperature, the exponent reaches $2\beta J\approx5$--$6$, a passive factor of order
$10^2$--$10^3$. That is real protection, and it is far from the
superconducting-circuit regime, where $\beta E_J\approx240$~\cite{nathan2025}. The
division of labor is then a formula rather than a hope: the hardware share of error
suppression is $e^{2\beta J}$, and measurement supplies the
rest~\cite{campagneibarcq2020,sivak2023}. $\beta J$ becomes the design variable,
raised by the host's margin (graphene multiplies the exponent,
Sec.~\ref{sec:graphene}), by the write chain's efficiency, and by pitch. Drawn
confinement supplies the discretization itself: site electrodes at the lattice
points trap an electron register, and a weak, wide drawn envelope over many cells
discretizes the spectrum of one encoded mode and shapes its finite-energy codewords
at the standard commutation cost, here as a design number: $12.75$\,dB codewords at
the $47$\,mK gap (GaAs, $1$\,T). On the graded backbone the lattice extends to an
equal-flux family, $a(x)=\sqrt{\pi}\lB(x)$, the same code lattice at every zoom
level, with transport carrying grid states between coarse and fine cells.
Measurement stabilization through the platform's own instruments and engineered
dissipation remain available as the canonical
routes~\cite{campagneibarcq2020,sivak2023,deneeve2022,lachancequirion2024}.

Grid states are also the fuel that completes a Gaussian machine: given them,
Gaussian operations and vacuum suffice for universality~\cite{baragiola2019}, so the
drawn cubic of Sec.~\ref{sec:demo} stands as a capability demonstration and a second
route rather than a requirement. Reads stay sorted by register: the transmission
comb reads the Landau index, and the dispersive index--position wire reads the gauge
register modulo the lattice, structurally a characteristic-function measurement of
the guiding-center mode and the platform's native route to grid-state tomography,
with its resolution and backaction as an open specification (Table~\ref{tab:bar}).
The comb-family parity reads the logical subsystem. Table~\ref{tab:bar} collects
the requirements for realizing the architecture, read from the demonstrated-GKP record. The
hardware-encoded lattice is drawable at lithographic cost and protectable at modest
passive depth. Its remaining requirements are engineering, none of which we find to be
impossible on its face; and it is one application of the platform, not the goal of the program.

\begin{table}[t]
\caption{\label{tab:bar} Requirements for realizing hardware-encoded grid states,
from the demonstrated-GKP record and the hardware-encoding proposals.}
\begin{ruledtabular}
\begin{tabular}{p{0.42\columnwidth}p{0.5\columnwidth}}
Requirement & Status here \\
\hline
1. The Hamiltonian shown (lattice measured, not inferred) & Write chain + costs
(Table~\ref{tab:gkp}); comb/transport spectroscopy of the drawn lattice: designed \\
2. Grid states quantified (stabilizer expectations as effective squeezing, dB) &
Source: transport squeezing [Eq.~\eqref{eq:slaw}] + drawn-envelope shaping; readout
chain open (item 6) \\
3. Logical qubit exercised (half-cell Paulis; logical readout) & Drawn displacements
native; fidelity budget via the write chain; open \\
4. Stabilization named and budgeted (gap is zero by structure) & Passive route
quantified ($2\beta J\approx5$--$6$ at the GaAs point; envelope spectrum:
$12.75$\,dB at a $47$\,mK gap); measurement and dissipative routes
canonical~\cite{sivak2023,deneeve2022} \\
5. The coherence number & Johnson floor predicted (ms-class at $\mu$m standoffs);
surface channel unmeasured at lithographic standoffs; the opening
experiment (Sec.~\ref{sec:limits}) \\
6. Same-mode input--output (initialize, operate, read the encoded mode) & Index
register owned (comb); gauge/syndrome chain specified as the open requirement \\
\end{tabular}
\end{ruledtabular}
\end{table}

\section{Limits, the coherence budget, and the opening experiment}\label{sec:limits}

\begin{figure}[t]
  \centering
  \includegraphics[width=\columnwidth]{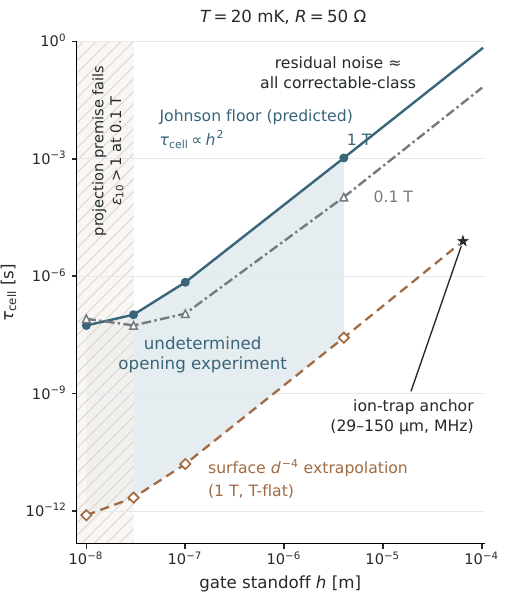}
  \caption{\textbf{The coherence budget and the opening experiment.} The Johnson
  floor is calculable (solid and dash-dotted lines; $\tau\propto B h^2/TR$,
  ms-class at micron standoffs). The surface channel is measured only at
  $29$--$150\,\mu$m and MHz frequencies (the anchor point); its $d^{-4}$
  extrapolation spans fifteen orders of magnitude in noise power and violates the
  projection premise where it predicts the shortest times (hatched region). The
  window between floor and extrapolation (shaded) is undetermined by existing data;
  the near-surface spectrum at nanometer distances and sub-MHz frequencies is the
  platform's first measurement, performable with the platform's own instruments. At
  micron standoffs the residual noise is almost entirely common-mode, the error
  class the code of Sec.~\ref{sec:grid} corrects.}
  \label{fig:coherence}
\end{figure}

\emph{Resolution limits.} The drawing has a native pixel ($\lB$), a standoff kernel
(features below $\sim h$ cost exponentially), a validity margin
($e\varphi\ll\hbar\omega_c$ on the sampled region, with the mixing budget of
Sec.~\ref{sec:writelaw}), level-$n$ blind spots, and, for non-Gaussian operation,
the $\gamma$ and ripple tolerances of Sec.~\ref{sec:demo}.

\emph{The coherence budget.} The guiding-center mode's exposure is structural: a
zero-frequency mode samples environmental fields at zero frequency through the same
transfer function as the write path, with diffusion and dephasing kernels in closed
form (a two-point superposition at the drawn-lattice separation $2\sqrt{\pi}\lB$ is
the reference decay, Sec.~\ref{sec:grid}). The Johnson floor is a genuine
prediction:
$\tau_{\rm cell}\simeq 5\pi^2\hbar B_0h^2/(8e\,s^2k_BTR)$ per written-gate geometry,
giving milliseconds at micron standoffs ($1$\,T, $20$\,mK, $50\,\Omega$), with gate
orientation exactly protecting one guiding-center quadrature (strip noise is
quadrature-selective). The surface channel is the unmeasured one: trap
measurements establish $d^{-4}$ field-noise scaling at $29$--$150\,\mu$m and MHz
frequencies; extrapolating to lithographic standoffs spans fifteen orders of
magnitude in power, is capped by the unmeasured patch correlation length, and
violates its own projection premise exactly where it predicts picosecond times. At
the standoffs fine drawing requires, the coherence time is therefore
undetermined by existing data, bounded between the Johnson floor and an
extrapolation that cannot hold as written. The deciding measurement is self-hosted:
the near-surface noise spectrum at nanometer standoffs and sub-MHz frequencies,
characterized with the platform's own instruments (comb linewidth under injected and
ambient noise, a drawn two-path interferometer, the cycle run as its own Ramsey). We
state this as the program's opening experiment. The near-surface electric-field noise spectrum in this corner is unmeasured, and ion-trap anomalous heating, the $1/f$
dephasing of gated quantum dots, and the helium-interface program each own an open
problem that lives in it. The budget also quantifies a design tension and its
levers: writing wants small $h$, predictable-and-correctable noise lives at large
$h$ (at micron standoffs the residual noise is almost entirely common-mode, the
class the code of Sec.~\ref{sec:grid} corrects); two-tier gate layers and the host
fork (vacuum
interface versus in-material, where the noise physics is different and largely
unexplored for this mode) are the natural iterations.

\emph{Stiffness as a design knob.} The field sets one stiffness
($\lB\propto B^{-1/2}$, drift response $\propto1/B$). The drawn landscape
sets another. A confined guiding center sits pinned to a drawn contour, and
quasi-static noise displaces the contour by the ratio
$\delta\varphi_{\rm noise}/|\nabla\varphi_{\rm drawn}|$. The noise floor is
absolute, but the reference gradient is the designer's, bounded only by the validity
margin on the sampled region (a margin the host's effective mass raises by
$m_e/m^{*}$). Confinement likewise converts the free zero-mode into a drawn
oscillator whose stiffness is the written curvature. The free-mode budget above is
thus the worst case by construction; the confined-mode budget, and the measured
spectrum, complete it.

\emph{The clock constraint.} Static drawings generate autonomous flows; cyclic
squeezing and parametric gain require the transit clock (spatially synchronized
static patterns) or switched programming. No cyclic claim in this architecture is
ever a static landscape delivering free energy.

\section{Outlook}

On the guiding-center plane, phase space is
laboratory space, and writing Hamiltonians is lithography. The write chain makes this
sentence quantitative. The theory backbone gives it input and output, drawn landscapes give
it its physics, the field's oldest open transition with its three constraints is removed
and the founding spectrum of two-dimensional matter with its flux axis is set on a dial.
The quantum computing architecture thrust rides the same surface at its quantified depth.

\begin{acknowledgments}
The author conceived the study, conducted the derivations and the wrote the physics case. The AI systems Claude Fable~5 and GPT-6 Astra were used to verify the derivations and configure simulations and figures with all settings and configuration of the physical processes directed by the author. The author takes sole responsibility for the scientific content of the paper.
\end{acknowledgments}

\bibliography{refs}

\end{document}